\documentclass[conference]{IEEEtran}

\IEEEoverridecommandlockouts
\usepackage{tikz}
\usetikzlibrary{calc}
\usepackage{microtype}
\usepackage{cite}
\usepackage[normalem]{ulem}
\usepackage{amsmath,amssymb,amsfonts,amsthm,verbatim,mathtools}
\usepackage{algorithmic}
\usepackage{graphicx}
\usepackage{textcomp}
\usepackage[draft,bookmarks=false]{hyperref}
\usepackage{xcolor}
\usepackage{pgfplots}
\usepackage{blindtext}
\pgfplotsset{compat=1.7,
emphasize/.code args={#1:#2with#3}{
    \pgfplotsextra{
            \draw[fill=#3] ({axis cs:#1,0} |- {axis description cs:0,0}) 
            rectangle ({axis cs:#2,0} |- {axis description cs:0,1});
        }
    }
}
\usepackage[utf8]{inputenc}
\usepackage[T1]{fontenc}

\def\BibTeX{{\rm B\kern-.05em{\sc i\kern-.025em b}\kern-.08em
    T\kern-.1667em\lower.7ex\hbox{E}\kern-.125emX}}

\renewcommand{\L}{\mathcal{L}}
\newcommand{\F}{\mathbb{F}}
\newcommand{\A}{\mathcal{A}}
\newcommand{\M}{\mathcal{M}}
\newcommand{\C}{\mathcal{C}}

\newcommand{\Ebar}{\vphantom{\mathcal E}\smash{\overline{\mathcal E}}}
\renewcommand{\H}{\operatorname{H}}

\newtheorem{definition}{Definition}
\newtheorem{lemma}[definition]{Lemma}
\newtheorem{proposition}[definition]{Proposition}
\newtheorem{theorem}[definition]{Theorem}

\newtheorem{example}[definition]{Example}
\newtheorem{corollary}[definition]{Corollary}

\newtheorem{remark}[definition]{Remark}

\renewcommand{\baselinestretch}{0.96}

\usepackage[switch]{lineno}

\begin{document}

\title{Entropic \(q\)-polymatroids and representability by rank-metric codes}


 \author{%
   \IEEEauthorblockN{Johan Vester Dinesen
   \thanks{This publication has emanated from research conducted with the financial support of the European Union MSCA Doctoral Networks (HORIZON-MSCA-2021-DN-01, Project 101072316) and the Jubilee Fund of the Foundation for Aalto University Science and Technology.
}
}
              \IEEEauthorblockA{Department of Mathematics and Systems Analysis, Aalto University, Finland  \\
                   johan.dinesen@aalto.fi
                }
 }

\maketitle

\begin{abstract}We study entropic \(q\)-polymatroids and their representability by rank-metric codes. We show that every representable \(q\)-polymatroid is entropic and that the closure of the entropic \(q\)-rank region is compact and convex. Transferring information and linear-rank inequalities to the subspace lattice yields obstructions to entropy representations and representability by rank-metric codes. In particular, we show that the V\'amos \(q\)-matroid introduced by Gluesing-Luerssen and Jany is neither representable by a rank-metric code nor almost entropic. Finally, for every prime power \(q\) and ambient dimension \(n\geq3\), representable \(q\)-polymatroids form a proper subclass of the entropic ones, while almost-entropic \(q\)-polymatroids form a proper subclass of all \(q\)-polymatroids.
\end{abstract}

\section{Introduction}

Matroids and polymatroids provide combinatorial models of dependence with fundamental connections to linear algebra, coding theory, and information theory \cite{Oxley,Edmonds1970,5705535}. Representable matroids arise from matrices over finite fields and are naturally associated with linear codes \cite{Oxley}, with several code invariants determined by the associated matroid \cite{https://doi.org/10.1002/sapm1976552119}. On the information-theoretic side, the joint entropy of a family of random variables defines a polymatroid function \cite{FUJISHIGE197855}. Determining which polymatroids arise from random variables is a central problem in information theory \cite{681320}. Information inequalities give necessary conditions for entropy representations, while linear-rank inequalities give necessary conditions for linear representability \cite{681320,Ingleton1971,7042291}, and can therefore be used to prove non-representability. A standard example is the Ingleton inequality, whose violation by the V\'amos matroid proves that it is not representable over any field.

Matrix rank-metric codes induce $q$-polymatroids, where subsets are replaced by subspaces of a finite-dimensional vector space, and properties of the code are reflected in the associated rank function \cite{Shiromoto,Gorla_2019,Jany2022}. Determining which $q$-polymatroids are representable by rank-metric codes is a natural problem, particularly since asymptotically almost all $q$-matroids are not representable by vector rank-metric codes \cite{degen2025mostqmatroids}. In \cite{Jany2022}, a $q$-analogue of the V\'amos matroid was introduced and, by passing to an associated ordinary matroid, shown not to be representable by any $\F_{q^m}$-linear vector rank-metric code. Whether it is representable by an arbitrary $\F_q$-linear matrix rank-metric code was left open, making it a natural test case for whether linear-rank inequalities can also yield non-representability results in the subspace-lattice setting.

Entropy on finite lattices was studied in \cite{Harremoes2018}, where entropic functions, functional dependence, and information inequalities are considered in a general lattice-theoretic setting. We specialize this framework to $q$-polymatroids, complementing the information-theoretic perspective on secure network coding in \cite{byrne2026qpolymatroidframeworkinformationleakage}. Since subspace lattices are atomistic, entropy representations can be described through random variables indexed by projective points, linking them to ordinary polymatroids through projectivization. Building on the entropy characterization in \cite{dinesen2025}, we transfer information and linear-rank inequalities to the subspace-lattice setting. In particular, we give an alternative proof of the non-representability of the V\'amos $q$-matroid, which also follows from \cite{alfarano2026representabilityqmatroidsrankmetriccodes}, and show that it is not almost entropic. Finally, we study the geometry of the entropic and almost-entropic $q$-rank regions and establish strict separations for every prime power $q$ and ambient dimension $n\geq3$.

\section{Polymatroids and Rank-Metric Codes}
\subsection{Polymatroids and \texorpdfstring{$q$}{q}-Polymatroids}

A finite lattice $\mathcal L$ is a finite partially ordered set in which every pair $x,y\in\mathcal L$ has a greatest lower bound $x\wedge y$, called the \emph{meet}, and a least upper bound $x\vee y$, called the \emph{join}.

\begin{definition}[\textbf{Polymatroid function}]
\label{def:polymatroid-function}
Let $\mathcal L$ be a finite lattice. A function $r\colon\mathcal L\to\mathbb R_{\geq0}$ is a \emph{polymatroid function} if
\begin{enumerate}
    \item $r(x)\leq r(y)$ whenever $x\leq y$;
    \item $r(x)+r(y)\geq r(x\vee y)+r(x\wedge y)$ for all $x,y\in\mathcal L$.
\end{enumerate}
\end{definition}

Thus, following \cite{Harremoes2018}, a polymatroid function is a non-negative, increasing, and submodular function on $\mathcal L$. We consider only the following two types of lattices. If $N$ is a finite set, then $P(N)$ denotes the Boolean lattice of subsets of $N$, with meet $S\cap T$ and join $S\cup T$. Throughout the remainder of the paper, $E$ denotes a finite-dimensional $\F_q$-vector space, and $\L(E)$ denotes its lattice of subspaces, with meet $U\cap V$ and join $U+V$. Their natural lattice rank functions, given by the respective height functions, are $S\mapsto |S|$ and $V\mapsto\dim V$.

\begin{definition}[\textbf{{Polymatroids and $q$-polymatroids}}]
When $\mathcal L=P(N)$, we call $(N,r)$ a \emph{polymatroid} if $r$ is a polymatroid function satisfying $r(S)\leq|S|$ for every $S\subseteq N$; if $r$ is integer-valued, then $(N,r)$ is a \emph{matroid}. When $\mathcal L=\L(E)$, we call $(E,\rho)$ a \emph{$q$-polymatroid} if $\rho$ is a polymatroid function satisfying $\rho(V)\leq\dim V$ for every $V\leq E$; if $\rho$ is integer-valued, then $(E,\rho)$ is a \emph{$q$-matroid}. We refer to $r$ and $\rho$ as rank functions, while \emph{polymatroid function} refers to the general lattice-theoretic notion of Definition~\ref{def:polymatroid-function}.
\end{definition}
\begin{remark}
The bound $r(S)\leq|S|$ is not part of the usual definition of a polymatroid but is imposed here to parallel the $q$-polymatroid rank bound.
\end{remark}

A basic example of a $q$-matroid is the \emph{uniform $q$-matroid} $\mathcal U_{n,k}=(\F_q^n,\rho)$ of rank $k$, where $\rho(V)=\min\{k,\dim V\}$ for every $V\leq\F_q^n$. The ordinary uniform matroid of rank $k$ on an $n$-element set is defined analogously by $r(S)=\min\{k,|S|\}$.

Throughout the paper, all random variables are discrete and finite-valued, and all entropies and logarithms use the same fixed base. We denote the entropy of a random variable $\mathbf X$ by $\H(\mathbf X)$. For a family $\mathbf X=(\mathbf X_i)_{i\in I}$ and $S\subseteq I$, write $\mathbf X_S=(\mathbf X_i)_{i\in S}$, with $\mathbf X_\varnothing$ constant. We say that $\mathbf Y$ \emph{determines} $\mathbf X$ if
$\H(\mathbf X\mid\mathbf Y)=0$, equivalently, if
$\mathbf X=f(\mathbf Y)$ almost surely for some function $f$. Two random variables are \emph{informationally equivalent} if they determine one another.

\begin{definition}[\textbf{Entropic polymatroid function}]
\label{def:polymatroid-function-entropic}
Let $\mathcal L$ be a finite lattice and let $r$ be a polymatroid function on $\mathcal L$. We say that $r$ is \emph{entropic} if there exist a family of random variables $(\mathbf X_x)_{x\in\mathcal L}$ and a constant $c>0$ such that $r(x)=c\H(\mathbf X_x)$ for every $x\in\mathcal L$, and such that $\mathbf X_{x\vee y}$ and $(\mathbf X_x,\mathbf X_y)$ are informationally equivalent for all $x,y\in\mathcal L$.
\end{definition}
Following the functional-dependence framework of \cite{Harremoes2018}, we make explicit the requirement that lattice joins correspond to joint information; the constant $c>0$ accommodates the rank normalizations used throughout this paper.

\begin{definition}[\textbf{Representable polymatroid}]
Let $(N,r)$ be a polymatroid. We say that $(N,r)$ is \emph{$\F_q$-representable} if there exist finite-dimensional $\F_q$-subspaces $W_i$ of a common vector space, indexed by $i\in N$, and a constant $c>0$ such that $r(S)=c\dim(\sum_{i\in S}W_i)$ for every $S\subseteq N$.
\end{definition}

Every $\F_q$-representable polymatroid is entropic. Indeed, let $\mathbf Z$ be uniformly distributed on the ambient vector space and, for each $i\in N$, let $\mathbf X_i$ be the image of $\mathbf Z$ under a linear map with row space $W_i$. Then $\H(\mathbf X_S)=\log(q)\dim(\sum_{i\in S}W_i)$ for every $S\subseteq N$, and hence $r(S)=\frac{c}{\log(q)}\H(\mathbf X_S)$.

A $q$-polymatroid on $E$ naturally induces a polymatroid on the projective points of $E$. The resulting polymatroids are precisely those whose rank functions depend only on the subspace spanned by a set of projective points. This construction was introduced for $q$-matroids in \cite{JohnsenPratiharVerdure2023} and further studied in \cite{doi:10.1137/22M1494567}. These results extend straightforwardly to general $q$-polymatroids; we give the corresponding rank-function formulation, which will be useful when relating entropy functions on the subspace lattice to ordinary polymatroids.

Let $\mathcal A(E)=\{p\leq E\mid\dim p=1\}$. If $\dim E=n$, then $\mathcal A(E)$ is identified with the point set of the projective space $\operatorname{PG}(n-1,q)$, whose points are the one-dimensional subspaces of $\F_q^n$. For $S\subseteq\mathcal A(E)$, write $\langle S\rangle=\sum_{p\in S}p$ and define $\operatorname{cl}_{\mathrm{PG}}(S)=\mathcal A(\langle S\rangle)$.


\begin{proposition}
\label{prop:projectivization-correspondence}
Let $(E,\rho)$ be a $q$-polymatroid. Then $(\mathcal A(E),r_\rho)$, where $r_\rho(S)=\rho(\langle S\rangle)$ for $S\subseteq\mathcal A(E)$, is a polymatroid satisfying $r_\rho(S)=r_\rho(\operatorname{cl}_{\mathrm{PG}}(S))$ for every $S\subseteq\mathcal A(E)$.

Conversely, let $(\mathcal A(E),r)$ be a polymatroid satisfying $r(S)=r(\operatorname{cl}_{\mathrm{PG}}(S))$ for every $S\subseteq\mathcal A(E)$. Then $(E,\rho_r)$, where $\rho_r(V)=r(\mathcal A(V))$ for $V\leq E$, is a $q$-polymatroid. Moreover, the two constructions are mutually inverse.
\end{proposition}
\begin{proof}
The forward direction follows from the projectivization construction in \cite{JohnsenPratiharVerdure2023}. Conversely, define $\rho_r(V)=r(\mathcal A(V))$. Monotonicity is immediate. Choose $p_1,\ldots,p_k\in\mathcal A(V)$ corresponding to a basis of $V$. Then $\operatorname{cl}_{\mathrm{PG}}(\{p_1,\ldots,p_k\})=\mathcal A(V)$, so $\rho_r(V)=r(\{p_1,\ldots,p_k\})\leq k=\dim V$. For $U,V\leq E$, the identities $\mathcal A(U)\cap\mathcal A(V)=\mathcal A(U\cap V)$ and $\operatorname{cl}_{\mathrm{PG}}(\mathcal A(U)\cup\mathcal A(V))=\mathcal A(U+V)$ give submodularity.
\end{proof}

\vspace{-2pt}
We recall restriction and contraction from \cite{Jany2022}.

\begin{definition}[\textbf{Restriction and contraction}]
Let $\mathcal M=(E,\rho)$ be a $q$-polymatroid and let $Z\leq E$. The \emph{restriction} of $\mathcal M$ to $Z$ is $\mathcal M|_Z=(Z,\rho|_Z)$, where $\rho|_Z(V)=\rho(V)$ for every $V\leq Z$. Let $\pi\colon E\to E/Z$ be the canonical projection. The \emph{contraction} of $Z$ from $\mathcal M$ is $\mathcal M/Z=(E/Z,\rho_{/Z})$, where $\rho_{/Z}(W)=\rho(\pi^{-1}(W))-\rho(Z)$ for every $W\leq E/Z$.
\end{definition}

\subsection{Rank-Metric Codes and Representability of \texorpdfstring{$q$}{q}-Polymatroids}

Let $m,n$ be positive integers. The \emph{rank distance} on $\F_q^{n\times m}$ is $d_{\mathrm{rk}}(X,Y)=\operatorname{rk}(X-Y)$ for $X,Y\in\F_q^{n\times m}$. For background on rank-metric codes and their applications, see \cite{Gorla2021,bartz2022rankmetriccodesapplications,gruica2023rankmetriccodesparameters}.

\begin{definition}[\textbf{Rank-metric code}]
A \emph{rank-metric code} is an $\F_q$-linear subspace $\C\leq\F_q^{n\times m}$ equipped with the rank distance inherited from $\F_q^{n\times m}$.
\end{definition}

For a non-zero rank-metric code $\C$, its minimum rank distance is $d_{\mathrm{rk}}(\C)=\min\{\operatorname{rk}(X)\mid X\in\C\setminus\{0\}\}$. The rank-metric Singleton bound states that $\dim\C\leq\max\{m,n\}\bigl(\min\{m,n\}-d_{\mathrm{rk}}(\C)+1\bigr)$, and $\C$ is called a \emph{maximum rank distance} (MRD) code if equality holds in the rank-metric Singleton bound.


For $V\leq\F_q^n$, define the shortening $\C(V)=\{X\in\C\mid\operatorname{colsp}(X)\leq V\}$. The code $\C$ induces the $q$-polymatroid $\mathcal M_{\C}=(\F_q^n,\rho_{\C})$, where $\rho_{\C}(V)=(\dim\C-\dim\C(V^\perp))/m$ for every $V\leq\F_q^n$. When $m\geq n$, an MRD code $\C\leq\F_q^{n\times m}$ with $d_{\mathrm{rk}}(\C)=n-k+1$ induces the uniform $q$-matroid $\mathcal M_{\C}=\mathcal U_{n,k}$ \cite{JurriusPellikaan2018}. This parallels the Hamming setting, where an MDS code induces a uniform matroid.

\begin{definition}[\textbf{Representable $q$-polymatroid}]
Let $\mathcal M=(E,\rho)$ be a $q$-polymatroid with $\dim E=n$. We say that $\mathcal M$ is $\F_q^{n\times m}$-\emph{representable} if there exist a rank-metric code $\C\leq\F_q^{n\times m}$ and an $\F_q$-linear isomorphism $\varphi\colon E\to\F_q^n$ such that $\rho(V)=\rho_{\C}(\varphi(V))$ for every $V\leq E$.
\end{definition}

The following result gives an information-theoretic description of the $q$-polymatroid induced by a rank-metric code.

\begin{theorem}[\hspace{-0.03mm}\cite{dinesen2025}]
\label{thm:rank-metric-entropy}
Let $\C\leq\F_q^{n\times m}$ be a rank-metric code. For $V\leq\F_q^n$, let $\pi_V\colon\C\to\C/\C(V^\perp)$ be the canonical quotient map, and let $\mathbf Z_V$ be the random variable obtained by applying $\pi_V$ to a uniformly distributed element of $\C$. Then $\H(\mathbf Z_V)=m\log(q)\rho_{\C}(V)$, and $\H(\mathbf Z_{V_1},\ldots,\mathbf Z_{V_\ell})=\H(\mathbf Z_{V_1+\cdots+V_\ell})$ for all $V_1,\ldots,V_\ell\leq\F_q^n$.
\end{theorem}

In particular, Theorem~\ref{thm:rank-metric-entropy}, together with the natural factorization of the quotient maps, yields that every representable $q$-polymatroid is entropic in the sense of Definition~\ref{def:polymatroid-function-entropic}.

\section{Entropic \texorpdfstring{$q$}{q}-Polymatroids}

We now specialize the lattice-theoretic notion of entropic polymatroid functions to $q$-polymatroids. Recall that $\L(E)$ is atomistic, so every subspace $V\leq E$ is the join of the one-dimensional subspaces it contains. This motivates the following notion of subspace consistency, which we introduce to describe entropy representations using only projective-point-indexed random variables.

\begin{definition}[\textbf{Subspace-consistent random variables}]
\label{def:subspace-consistent}
Let $\mathbf X=(\mathbf X_p)_{p\in\mathcal A(E)}$ be a family of random variables. We say that $\mathbf X$ is \emph{subspace-consistent} if $\langle S\rangle=\langle T\rangle$ implies $\H(\mathbf X_S)=\H(\mathbf X_T)$ for all $S,T\subseteq\mathcal A(E)$.
\end{definition}

Since $\operatorname{cl}_{\mathrm{PG}}(S)=\mathcal A(\langle S\rangle)$ and $\langle\operatorname{cl}_{\mathrm{PG}}(S)\rangle=\langle S\rangle$, a family $\mathbf X=(\mathbf X_p)_{p\in\mathcal A(E)}$ is subspace-consistent if and only if $\H(\mathbf X_S)=\H(\mathbf X_{\operatorname{cl}_{\mathrm{PG}}(S)})$ for every $S\subseteq\mathcal A(E)$.

\begin{proposition}
\label{prop:entropic-q-polymatroid-characterization}
Let $\rho\colon\L(E)\to\mathbb R_{\geq0}$ satisfy $\rho(0)=0$. Then $\rho$ is an entropic polymatroid function on $\L(E)$ if and only if there exist a subspace-consistent family of random variables $\mathbf X=(\mathbf X_p)_{p\in\mathcal A(E)}$ and a constant $c>0$ such that $\rho(V)=c\H(\mathbf X_{\mathcal A(V)})$ for every $V\leq E$.
\end{proposition}

\begin{proof}
Suppose first that $\rho$ is entropic on $\L(E)$, and let $(\mathbf Z_V)_{V\leq E}$ and $c>0$ be as in Definition~\ref{def:polymatroid-function-entropic}. For each $p\in\mathcal A(E)$, set $\mathbf X_p=\mathbf Z_p$. For any non-empty $S\subseteq\mathcal A(E)$, repeated application of Definition~\ref{def:polymatroid-function-entropic} shows that $\mathbf Z_{\langle S\rangle}$ and $\mathbf X_S$ are informationally equivalent. Hence $\H(\mathbf X_S)=\H(\mathbf Z_{\langle S\rangle})$, which also holds for $S=\varnothing$ since $\rho(0)=0$. Thus $\mathbf X$ is subspace-consistent, and since $\langle\mathcal A(V)\rangle=V$, we have $\rho(V)=c\H(\mathbf X_{\mathcal A(V)})$ for every $V\leq E$.

Conversely, suppose that $\mathbf X$ is subspace-consistent and that $\rho(V)=c\H(\mathbf X_{\mathcal A(V)})$ for every $V\leq E$. Monotonicity follows from monotonicity of entropy, and submodularity follows from entropy submodularity, subspace consistency, and the identities $\mathcal A(U)\cap\mathcal A(V)=\mathcal A(U\cap V)$ and $\langle\mathcal A(U)\cup\mathcal A(V)\rangle=U+V$. For each $V\leq E$, define $\mathbf Z_V=\mathbf X_{\mathcal A(V)}$. Since $\mathcal A(U)\cup\mathcal A(V)\subseteq\mathcal A(U+V)$, $\mathbf Z_{U+V}$ determines $(\mathbf Z_U,\mathbf Z_V)$. Moreover, subspace consistency gives $\H(\mathbf Z_U,\mathbf Z_V)=\H(\mathbf Z_{U+V})$, so $(\mathbf Z_U,\mathbf Z_V)$ also determines $\mathbf Z_{U+V}$. Thus they are informationally equivalent, and Definition~\ref{def:polymatroid-function-entropic} shows that $\rho$ is entropic.
\end{proof}
\vspace{-2pt}

The class of entropic $q$-polymatroids is preserved under restriction. Indeed, if $(\mathbf X_p)_{p\in\mathcal A(E)}$ is a subspace-consistent entropic representation of $\M=(E,\rho)$ with scaling constant $c$, then $(\mathbf X_p)_{p\in\mathcal A(Z)}$ is still subspace-consistent and satisfies $\rho(V)=c\H(\mathbf X_{\mathcal A(V)})$ for every $V\leq Z$, and hence the restriction $\M|Z$ is entropic. For contraction, if $\pi\colon E\to E/Z$ is the quotient map, then
$\rho_{/Z}(W)=c\H(\mathbf X_{\mathcal A(\pi^{-1}(W))}\mid\mathbf X_{\mathcal A(Z)})$
for every $W\leq E/Z$. However, fixing a value of $\mathbf X_{\mathcal A(Z)}$ need not yield an entropy function satisfying the $q$-polymatroid rank bound. We return to this point after introducing almost-entropic $q$-polymatroids, where we show that contractions of almost-entropic $q$-polymatroids are again almost entropic; in particular, every contraction of an entropic $q$-polymatroid is almost entropic.

\begin{lemma}
\label{lem:independent-concatenation}
Let $\mathbf X^{(1)},\ldots,\mathbf X^{(t)}$ be mutually independent subspace-consistent families indexed by $\mathcal A(E)$, and define their coordinate-wise concatenation $\mathbf Z=(\mathbf Z_p)_{p\in\mathcal A(E)}$ by $\mathbf Z_p=(\mathbf X_p^{(1)},\ldots,\mathbf X_p^{(t)})$. Then $\mathbf Z$ is subspace-consistent and, for every $S\subseteq\mathcal A(E)$, $\H(\mathbf Z_S)=\sum_{j=1}^t \H(\mathbf X_S^{(j)})$.
\end{lemma}


\begin{proposition}
\label{prop:entropic-combinations}
Let $(E,\rho_1)$ and $(E,\rho_2)$ be $q$-polymatroids admitting entropic representations with the same scaling constant $c>0$. If $a,b\in\mathbb N_{> 0}$ and $\rho=(a\rho_1+b\rho_2)/(a+b)$, then $(E,\rho)$ is entropic.
\end{proposition}

\begin{proof}
Take $a$ independent copies of an entropic representation of $\rho_1$ and $b$ independent copies of an entropic representation of $\rho_2$, all mutually independent. By Lemma~\ref{lem:independent-concatenation}, their coordinate-wise concatenation is subspace-consistent, and scaling by $c/(a+b)$ yields $\rho$.
\end{proof}

\section{Polyhedral Interpretation}

The results on entropic $q$-polymatroids from the previous section admit a natural geometric interpretation. For a finite lattice $\mathcal L$, the polyhedral viewpoint on entropic polymatroid functions was already considered in \cite{Harremoes2018}. The polymatroid functions on $\mathcal L$ form a polyhedral cone, whose normalization yields a polytope, and the entropic functions determine a distinguished subset together with its Euclidean closure. We now specialize this viewpoint to $q$-polymatroids and relate it to the $q$-rank polytope introduced in \cite{alfarano2025polytopeqrankfunctions}.

Fix $E=\F_q^n$ and an ordering of $\L(E)$. Every $q$-polymatroid rank function $\rho$ is identified with its $q$-rank vector $\nu_\rho=(\rho(V))_{V\in\L(E)}\in\mathbb R^{\L(E)}$. The boundedness, monotonicity, and submodularity axioms define the $q$-rank polytope $\mathcal P_q^n=\{\nu_\rho\mid \rho\text{ is a $q$-polymatroid rank function on }\F_q^n\}$.

We denote by $\mathcal E_q^n$ the subset of $\mathcal P_q^n$ consisting of entropic $q$-rank vectors. For $m\geq1$, let $$\mathcal R_{q,m}^n=\{\nu_\rho\in\mathcal P_q^n\mid(\F_q^n,\rho)\text{ is }\F_q^{n\times m}\text{-representable}\},$$ and write $\mathcal R_q^n=\bigcup_{m\geq1}\mathcal R_{q,m}^n$. Since every representable $q$-polymatroid is entropic, we have $\mathcal R_{q,m}^n\subseteq\mathcal R_q^n\subseteq\mathcal E_q^n\subseteq\mathcal P_q^n$.

We denote by $\Ebar_q^n$ the Euclidean closure of $\mathcal E_q^n$ in $\mathbb R^{\L(E)}$ and call it the \emph{almost-entropic $q$-rank region}. A $q$-polymatroid $(E,\rho)$ is called \emph{almost entropic} if $\nu_\rho\in\Ebar_q^n$. Since $\mathcal P_q^n$ is closed, $\Ebar_q^n$ is equivalently the closure of $\mathcal E_q^n$ relative to $\mathcal P_q^n$. 

For every $\nu_\rho\in\mathcal R_{q,m}^n$, we have $m\rho(V)\in\mathbb Z$ for every $V\leq E$, and hence $\mathcal R_{q,m}^n\subseteq\mathcal P_q^n\cap\frac{1}{m}\mathbb Z^{\L(E)}$. Thus each $\mathcal R_{q,m}^n$ is finite, and $\mathcal R_q^n$ is countable.

Proposition~\ref{prop:entropic-combinations} also has a geometric consequence. It shows that whenever two entropic $q$-rank vectors admit representations with the same scaling constant, every rational convex combination of them is again entropic. For arbitrary scaling constants, concatenation need not produce a prescribed convex combination exactly, but it can be used to approximate such a combination arbitrarily closely. This leads to the following basic structure of the entropic and almost-entropic regions.

\begin{proposition}
\label{prop:almost-entropic-basic}
The entropic region $\mathcal E_q^n$ is star-shaped about the origin. Its closure $\Ebar_q^n$ is a compact convex subset of $\mathcal P_q^n$.
\end{proposition}

\begin{proof}
Let $\nu_\rho\in\mathcal E_q^n$, and let $(\mathbf X,c)$ be an entropic representation of $\rho$. If $0<\lambda\leq1$, then $\lambda\rho$ is again a $q$-polymatroid rank function and $(\mathbf X,\lambda c)$ is an entropic representation of $\lambda\rho$. The zero $q$-rank function is represented by a family of constant random variables. Hence $\lambda \nu_\rho\in\mathcal E_q^n$ for every $0\leq\lambda\leq1$, so $\mathcal E_q^n$ is star-shaped about the origin.

We next show that every convex combination of two points in $\mathcal E_q^n$ belongs to $\Ebar_q^n$. Let $\nu_{\rho_1},\nu_{\rho_2}\in\mathcal E_q^n$ have entropic representations $(\mathbf X,c_1)$ and $(\mathbf Y,c_2)$, and fix $0<\lambda<1$. Choose positive integers $a_k,b_k$ such that $\frac{a_k}{b_k}\to\frac{c_1}{c_2}\frac{\lambda}{1-\lambda}$, and let $\mathbf Z^{(k)}$ be the coordinate-wise concatenation of $a_k$ independent copies of $\mathbf X$ and $b_k$ independent copies of $\mathbf Y$, with all copies mutually independent. By Lemma~\ref{lem:independent-concatenation}, $\mathbf Z^{(k)}$ is subspace-consistent and $\H(\mathbf Z^{(k)}_{\mathcal A(V)})=\frac{a_k}{c_1}\rho_1(V)+\frac{b_k}{c_2}\rho_2(V)$ for every $V\leq E$. Set $d_k=(a_k/c_1+b_k/c_2)^{-1}$ and $\lambda_k=(a_k/c_1)/(a_k/c_1+b_k/c_2)$. Then $d_k\H(\mathbf Z^{(k)}_{\mathcal A(V)})=\lambda_k\rho_1(V)+(1-\lambda_k)\rho_2(V)$ for every $V\leq E$, so $\lambda_k \nu_{\rho_1}+(1-\lambda_k)\nu_{\rho_2}\in\mathcal E_q^n$. By the choice of $a_k$ and $b_k$, we have $\lambda_k\to\lambda$, and therefore $\lambda \nu_{\rho_1}+(1-\lambda)\nu_{\rho_2}\in\Ebar_q^n$.

Now let $x,y\in\Ebar_q^n$ and fix $0\leq\lambda\leq1$. Choose sequences $x_k,y_k\in\mathcal E_q^n$ such that $x_k\to x$ and $y_k\to y$. By the preceding paragraph, $\lambda x_k+(1-\lambda)y_k\in\Ebar_q^n$ for every $k$. Moreover, $\lambda x_k+(1-\lambda)y_k\to\lambda x+(1-\lambda)y$. Since $\Ebar_q^n$ is closed, $\lambda x+(1-\lambda)y\in\Ebar_q^n$. Hence $\Ebar_q^n$ is convex.

Finally, $\mathcal P_q^n$ is closed and bounded in the finite-dimensional space $\mathbb R^{\L(E)}$, and is therefore compact. Since $\mathcal E_q^n\subseteq\mathcal P_q^n$ and $\mathcal P_q^n$ is closed, we have $\Ebar_q^n\subseteq\mathcal P_q^n$. Thus $\Ebar_q^n$ is a closed subset of the compact set $\mathcal P_q^n$, and is therefore compact.
\end{proof}

The passage to the almost-entropic region also restores a closure property that is not immediate for entropic $q$-polymatroids themselves. As observed in the previous section, restrictions of entropic $q$-polymatroids are entropic, whereas the corresponding statement for contractions does not follow directly from conditioning. At the level of almost-entropic $q$-polymatroids, however, both operations are preserved.

\begin{proposition}
\label{prop:almost-entropic-minors}
The class of almost-entropic $q$-polymatroids is preserved under restriction and contraction.
\end{proposition}
\begin{proof} 
Restriction follows by restricting the approximating entropic $q$-polymatroids, so we consider contraction.

First suppose that $(E,\rho)$ is entropic, with representation $(\mathbf X_V)_{V\leq E}$ and scaling constant $c>0$, and fix $Z\leq E$. Let $\pi\colon E\to E/Z$ be the quotient map. For every value $a$ of $\mathbf X_Z$ with non-zero probability, define
$h_a(W)=c\H(\mathbf X_{\pi^{-1}(W)}\mid \mathbf X_Z=a)$.
Conditioning preserves informational equivalence, so each $h_a$ is entropic on $\L(E/Z)$. Since $h_a(0)=0$, Proposition~\ref{prop:entropic-q-polymatroid-characterization} gives each $h_a$ a subspace-consistent representation indexed by $\mathcal A(E/Z)$. Since $\mathbf X_{\pi^{-1}(W)}$ determines $\mathbf X_Z$, we have
$\rho_{/Z}(W)=c\H(\mathbf X_{\pi^{-1}(W)}\mid\mathbf X_Z)=\sum_a\Pr(\mathbf X_Z=a)h_a(W)$. Thus $\rho_{/Z}$ is a convex combination of the entropic polymatroid functions $h_a$, which we approximate by rational convex combinations.

Let $a_1,\ldots,a_s$ be the values of $\mathbf X_Z$ with non-zero probability. For each $k$, choose integers $N_1^{(k)},\ldots,N_s^{(k)}\geq0$ with $\sum_{j=1}^sN_j^{(k)}=N^{(k)}$ and $N_j^{(k)}/N^{(k)}\to\Pr(\mathbf X_Z=a_j)$. Taking $N_j^{(k)}$ independent copies of the conditional representation corresponding to $a_j$, with all copies mutually independent, concatenating them coordinate-wise, and using scaling constant $c/N^{(k)}$, Lemma~\ref{lem:independent-concatenation} gives an entropic polymatroid function $h^{(k)}$ satisfying
$h^{(k)}(W)=\sum_{j=1}^s({N_j^{(k)}}/{N^{(k)}})h_{a_j}(W)$.
Hence $h^{(k)}(W)\to\rho_{/Z}(W)$ for every $W\leq E/Z$.

Set $\alpha_k=\max\{1,\max_{p\in\A(E/Z)}h^{(k)}(p)\}$. If $W\leq E/Z$ has dimension $d$ and $p_1,\ldots,p_d\in\A(E/Z)$ span $W$, then submodularity and non-negativity give
$h^{(k)}(W)\leq\sum_{i=1}^d h^{(k)}(p_i)\leq d\alpha_k$.
Hence $h^{(k)}/\alpha_k$ is an entropic $q$-polymatroid rank function. Since $h^{(k)}(p)\to\rho_{/Z}(p)\leq1$ for every $p\in\A(E/Z)$, we have $\alpha_k\to1$, and hence $h^{(k)}/\alpha_k\to\rho_{/Z}$. Thus the contraction of an entropic $q$-polymatroid is almost entropic.

Finally, if $(E,\rho)$ is almost entropic, let $(E,\rho^{(i)})$ be entropic $q$-polymatroids such that $\rho^{(i)}(V)\to\rho(V)$ for every $V\leq E$. By the preceding argument, each $\rho^{(i)}_{/Z}$ is almost entropic, and $\rho^{(i)}_{/Z}(W)\to\rho_{/Z}(W)$ for every $W\leq E/Z$. Since the almost-entropic region is closed, $\rho_{/Z}$ is almost entropic.
\end{proof}

We conclude this section by relating the $q$-rank polytope to the polymatroid polytope through projectivization. Let $\mathcal P(\mathcal A(E))$ denote the polytope of rank vectors of polymatroids on $\mathcal A(E)$, and let $\mathcal E(\mathcal A(E))$ denote its subset of entropic rank vectors. Define $\Phi\colon\mathcal P_q^n\to\mathcal P(\mathcal A(E))$ by $\Phi(\nu_\rho)=(\rho(\langle S\rangle))_{S\subseteq\mathcal A(E)}$. By Proposition~\ref{prop:projectivization-correspondence}, $\Phi$ is a linear isomorphism from $\mathcal P_q^n$ onto $\mathcal F_{\mathrm{PG}}=\{\nu_r\in\mathcal P(\mathcal A(E))\mid r(S)=r(\operatorname{cl}_{\mathrm{PG}}(S))\text{ for every }S\subseteq\mathcal A(E)\}$. Moreover, $\mathcal F_{\mathrm{PG}}$ is a face of $\mathcal P(\mathcal A(E))$, since $S\subseteq\operatorname{cl}_{\mathrm{PG}}(S)$ implies $r(S)\leq r(\operatorname{cl}_{\mathrm{PG}}(S))$, so each equality $r(S)=r(\operatorname{cl}_{\mathrm{PG}}(S))$ defines a face. Finally, Proposition~\ref{prop:entropic-q-polymatroid-characterization} gives $\Phi(\mathcal E_q^n)=\mathcal F_{\mathrm{PG}}\cap\mathcal E(\mathcal A(E))$.

\section{Linear Information Inequalities and Rank-Metric Codes}

Information inequalities provide necessary conditions for a polymatroid to admit an entropic representation. We first observe that such inequalities transfer directly to entropic $q$-polymatroids. Let $V_1,\ldots,V_t\leq E$ and, for $I\subseteq[t]$, write $V_I=\sum_{i\in I}V_i$, with $V_\varnothing=0$.

\begin{proposition}
\label{prop:information-inequality-transfer}
Let $(E,\rho)$ be an entropic $q$-polymatroid. Suppose that real coefficients $(\alpha_I)_{I\subseteq[t]}$ satisfy $\sum_{I\subseteq[t]}\alpha_I\H(\mathbf Y_I)\geq0$ for every family of random variables $\mathbf Y_1,\ldots,\mathbf Y_t$. Then $\sum_{I\subseteq[t]}\alpha_I\rho(V_I)\geq0$ for every $V_1,\ldots,V_t\leq E$.
\end{proposition}

\begin{proof}
Let $\mathbf X=(\mathbf X_p)_{p\in\mathcal A(E)}$ be a subspace-consistent representation of $(E,\rho)$ with scaling constant $c>0$, and set $\mathbf Y_i=\mathbf X_{\mathcal A(V_i)}$. For every $I\subseteq[t]$, subspace consistency gives $\H(\mathbf Y_I)=\H(\mathbf X_{\mathcal A(V_I)})=\rho(V_I)/c$. Applying the assumed information inequality and multiplying by $c$ gives the result.
\end{proof}

Proposition~\ref{prop:information-inequality-transfer} applies to arbitrary random variables; we now restrict to inequalities satisfied by dimensions of sums of vector subspaces. We call an inequality of the form $\sum_{I\subseteq[t]}\alpha_I\dim(\sum_{i\in I}W_i)\geq0$ an $\F_q$-\emph{linear-rank inequality} if it holds for every collection of subspaces $W_1,\ldots,W_t$ of a finite-dimensional $\F_q$-vector space. Such inequalities need not hold for arbitrary entropy functions, but they provide necessary conditions for linear representability. The rank-metric entropy representation of Theorem~\ref{thm:rank-metric-entropy} allows them to be transferred to representable $q$-polymatroids.

\begin{theorem}[\textbf{Linear-rank transfer}]
\label{thm:linear-rank-transfer}
Let real coefficients $(\alpha_I)_{I\subseteq[t]}$ define an $\F_q$-linear-rank inequality. If $(E,\rho)$ is $\F_q^{n\times m}$-representable, then $\sum_{I\subseteq[t]}\alpha_I\rho(V_I)\geq0$ for every $V_1,\ldots,V_t\leq E$.
\end{theorem}
\vspace{-6pt}
\begin{proof}
Let $\C\leq\F_q^{n\times m}$ and $\varphi\colon E\to\F_q^n$ represent $(E,\rho)$, and set $U_i=\varphi(V_i)$. Let $\pi_i=\pi_{U_i}$ be the quotient maps from Theorem~\ref{thm:rank-metric-entropy}. Denoting by $\C^*$ the dual space of $\C$ and by $\pi_i^*$ the dual map of $\pi_i$, set $W_i=\operatorname{im}(\pi_i^*)\leq\C^*$. For $I\subseteq[t]$, the combined map $\pi_I=(\pi_i)_{i\in I}$ satisfies $\operatorname{im}(\pi_I^*)=\sum_{i\in I}W_i$ and $\operatorname{rk}(\pi_I)=m\rho(V_I)$. Hence $\dim(\sum_{i\in I}W_i)=m\rho(V_I)$, and the result follows from the assumed linear-rank inequality.
\end{proof}
\vspace{-2pt}

The Ingleton inequality \cite{Ingleton1971} is a classical linear-rank inequality that holds for dimensions of sums of vector subspaces and hence for every representable polymatroid, but not for arbitrary entropic polymatroids. Its original form is obtained from the inequality below by replacing each rank $\rho(V_I)$ with $\dim(\sum_{i\in I}W_i)$. Applying Theorem~\ref{thm:linear-rank-transfer} gives the following $q$-analogue, which provides a necessary condition for rank-metric representability.

\begin{corollary}[\textbf{\textit{q}-Ingleton inequality}]
\label{cor:q-ingleton}
Let $(E,\rho)$ be an $\F_q^{n\times m}$-representable $q$-polymatroid and let $V_1,V_2,V_3,V_4\leq E$. Write $V_{ij}=V_i+V_j$ and $V_{ijk}=V_i+V_j+V_k$. Then
$\rho(V_{12})+\rho(V_{13})+\rho(V_{14})+\rho(V_{23})+\rho(V_{24})\geq\rho(V_1)+\rho(V_2)+\rho(V_{34})+\rho(V_{123})+\rho(V_{124})$.
\end{corollary}

In \cite{Jany2022}, a $q$-analogue of the V\'amos matroid was introduced and shown not to be representable by any $\F_{q^m}$-linear vector rank-metric code. The $q$-Ingleton inequality also excludes $\F_q$-linear matrix rank-metric representations.

\begin{example}
\label{ex:q-vamos}
Let $E=\F_q^8$ with basis $\mathcal B=\{b_1,\ldots,b_8\}$. The V\'amos $q$-matroid $\mathcal M=(E,\rho)$ of \cite{Jany2022} has rank $\rho(V)=\min\{\dim V,4\}$ except for the five subspaces $\langle b_1,b_2,b_3,b_4\rangle$, $\langle b_1,b_4,b_5,b_6\rangle$, $\langle b_2,b_3,b_5,b_6\rangle$, $\langle b_1,b_4,b_7,b_8\rangle$, and $\langle b_2,b_3,b_7,b_8\rangle$, which have rank $3$. Set $V_1=\langle b_1,b_4\rangle$, $V_2=\langle b_2,b_3\rangle$, $V_3=\langle b_5,b_6\rangle$, and $V_4=\langle b_7,b_8\rangle$. Using the notation of Corollary~\ref{cor:q-ingleton}, we have $\rho(V_{12})+\rho(V_{13})+\rho(V_{14})+\rho(V_{23})+\rho(V_{24})=15$. However, $\rho(V_1)+\rho(V_2)+\rho(V_{34})+\rho(V_{123})+\rho(V_{124})=16$. Thus, $\mathcal M$ violates the $q$-Ingleton inequality and is not $\F_q^{8\times m}$-representable for all $m\geq1$.
\end{example}

Taking the $V_i$ in the proof of Theorem~\ref{thm:linear-rank-transfer} to be the projective points of $E$ gives $r_\rho(S)=m^{-1}\dim(\sum_{p\in S}W_p)$ for every $S\subseteq\mathcal A(E)$. In particular, an $\F_q^{n\times m}$-representation of a $q$-matroid induces an $m$-multilinear representation of its projectivization, as also follows from \cite[Theorem~3.6 and Corollary~3.7]{alfarano2026representabilityqmatroidsrankmetriccodes} in the nondegenerate case. The restriction of the projectivization of the V\'amos $q$-matroid to $\{\langle b_i\rangle\mid i\in[8]\}$ is the classical V\'amos matroid, which admits no multilinear representation. Moreover, by Proposition~\ref{prop:entropic-q-polymatroid-characterization} and continuity, the projectivization of an almost-entropic $q$-polymatroid is almost entropic, as are all its restrictions. The V\'amos matroid violates the Zhang-Yeung inequality \cite{681320} on the ordered subsets $\{5,6\},\{7,8\},\{1,4\},\{2,3\}$, in the form used in the proof of Theorem~\ref{thm:strict-region-chain}. Thus the V\'amos $q$-matroid is not almost entropic.

We conclude by comparing the representable, entropic, almost-entropic, and full $q$-rank regions.
\begin{theorem}
\label{thm:strict-region-chain}
For every prime power $q$ and every $n\geq 3$,
\[
\mathcal R_q^n\subsetneq\mathcal E_q^n\subseteq\Ebar_q^n\subsetneq\mathcal P_q^n.
\]
\end{theorem}

\begin{proof}
For the first separation, we adapt a classical Ingleton counterexample (see, e.g., \cite{7042291}) to the subspace-lattice setting. Let $\mathbf C,\mathbf D$ be independent uniformly distributed binary random variables and set $\mathbf A=\min(\mathbf C,\mathbf D)$ and $\mathbf B=\max(\mathbf C,\mathbf D)$. Regarding these as $\F_q$-valued random variables, we have $\mathbf A+\mathbf B=\mathbf C+\mathbf D$. Let $\mathbf Z=(\mathbf A,\mathbf B,\mathbf C,0,\ldots,0)$ be an $\F_q^n$-valued random vector and, for each $p\in\mathcal A(E)$, choose a non-zero representative $v_p\in p$ and set $\mathbf X_p=v_p\cdot\mathbf Z$. Since linear evaluations on a spanning set determine all evaluations on its span, the family $(\mathbf X_p)_{p\in\mathcal A(E)}$ is subspace-consistent. Setting $c=\H(\mathbf Z)^{-1}$, Proposition~\ref{prop:entropic-q-polymatroid-characterization} shows that $\rho(V)=c\H(\mathbf X_{\mathcal A(V)})$ defines an entropic polymatroid function on $\L(E)$. Since $\rho(V)\leq1\leq\dim V$ for every non-zero subspace $V$, it is also a $q$-polymatroid rank function. Set $V_1=\langle e_1\rangle$, $V_2=\langle e_2\rangle$, $V_3=\langle e_3\rangle$, and $V_4=\langle e_1+e_2-e_3\rangle$. The corresponding random variables are, up to multiplication by non-zero scalars, $\mathbf A,\mathbf B,\mathbf C,\mathbf D$, respectively. The left-hand side of the $q$-Ingleton inequality is $\frac{15}{2}c\log(2)$, whereas the right-hand side is $c(\H(\mathbf A)+\H(\mathbf B)+6\log(2))$. Since $\mathbf A$ and $\mathbf B$ are dependent, $\H(\mathbf A)+\H(\mathbf B)>\H(\mathbf A,\mathbf B)=\frac{3}{2}\log(2)$. Thus $\rho$ violates the $q$-Ingleton inequality, proving $\mathcal R_q^n\subsetneq\mathcal E_q^n$.

For the second separation, we adapt the polymatroid constructed in the proof of \cite[Theorem~4]{681320} to the subspace-lattice setting. Let $E'=\langle e_1,e_2,e_3\rangle$ and $L=\langle e_1,e_2\rangle$, and define $\sigma\colon\L(E')\to\mathbb R$ by
\[
\sigma(V)=
\begin{cases}
0, & V=0,\\
1, & \dim V=1,\\
3/2, & \dim V=2,\ V\neq L,\\
2, & V=L\text{ or }V=E'.
\end{cases}
\]
The dimension bound and monotonicity are immediate. For submodularity, it suffices to consider incomparable subspaces $U,V\leq E'$. If at least one of them is one-dimensional, then $U\cap V=0$ and $\sigma(U+V)\leq2\leq\sigma(U)+\sigma(V)$. Otherwise, both are two-dimensional, and hence $\sigma(U+V)+\sigma(U\cap V)=3\leq\sigma(U)+\sigma(V)$. Thus $\sigma$ is a $q$-polymatroid rank function on $\L(E')$. Let $\pi\colon E\to E'$ be the projection onto the first three coordinates. Using $\pi(U+V)=\pi(U)+\pi(V)$ and $\pi(U\cap V)\leq\pi(U)\cap\pi(V)$, monotonicity and submodularity of $\sigma$, together with $\dim\pi(V)\leq\dim V$, imply that $\rho(V)=\sigma(\pi(V))$ defines a $q$-polymatroid rank function on $\L(E)$.

By Proposition~\ref{prop:information-inequality-transfer} and continuity, the Zhang-Yeung inequality \cite{681320} yields the following necessary condition for almost-entropic $q$-polymatroids:
\begin{align*}
&3\rho(V_{13})+3\rho(V_{14})+\rho(V_{23})+\rho(V_{24})+3\rho(V_{34})\\
&\geq\rho(V_1)+2\rho(V_3)+2\rho(V_4)+\rho(V_{12})+4\rho(V_{134})+\rho(V_{234}).
\end{align*}
Taking the same subspaces $V_1,V_2,V_3,V_4$ as above, we have $\rho(V_i)=1$ for all $i\in[4]$, $\rho(V_{12})=2$, $\rho(V_{ij})=3/2$ for all other pairs of distinct indices, and $\rho(V_{ijk})=2$ for all distinct $i,j,k\in[4]$. Hence the left-hand side is $33/2$, whereas the right-hand side is $17$. Thus $\rho$ is not almost entropic, proving $\Ebar_q^n\subsetneq\mathcal P_q^n$.
\end{proof} \vspace{-4pt}

For $n=2$, it follows from \cite[Theorem~6]{Harremoes2018}, after an arbitrarily small rescaling to enforce the dimension bound, that every $q$-polymatroid is almost entropic, so $\Ebar_q^2=\mathcal P_q^2$ for every prime power $q$. A more detailed study of the case $n=2$ and of the geometry of the $q$-rank regions more generally is left for future work.

\vspace{-2pt}

\section*{Acknowledgment}
The author would like to thank Eimear Byrne and Ragnar Freij-Hollanti for helpful discussions and feedback, which helped shape the direction and presentation of this work, and the anonymous reviewers for their constructive comments.

\renewcommand{\baselinestretch}{1}


\pagebreak

\section*{Artificial Intelligence Statement}
OpenAI's ChatGPT (GPT-5.6 Sol) was used for literature search, language editing, formatting, and assistance in checking mathematical arguments.

\bibliographystyle{IEEEtran}
\bibliography{references}

\end{document}